\documentclass[preprint,aps,showkeys,nofootinbib,11pt]{revtex4-1}
\usepackage{geometry}                
\usepackage{amsmath,amssymb,amsfonts,dcolumn,color,graphicx,graphics,latexsym,placeins,epsfig,tikz}
\usetikzlibrary{arrows,shapes}
\usepackage{subfigure,rotating,bm,mathrsfs}
\usepackage[title]{appendix}
\usepackage{psfrag}

\newcommand{\be}{\begin{equation}}
\newcommand{\ee}{\end{equation}}
\newcommand{\bear}{\begin{eqnarray}}
\newcommand{\eear}{\end{eqnarray}}
\newcommand{\ba}{\begin{array}}
\newcommand{\ea}{\end{array}}

\usepackage[pagebackref=false, colorlinks=true]{hyperref}
\hypersetup{linkcolor=red,         
                  citecolor=blue,        
                  filecolor=magenta,      
                  urlcolor=blue}          

\begin{document}

\title{\Large Quasinormal mode stability of a novel black hole shadow mimicker}

\author{Rajibul Shaikh}
\email{rajibulsk@isical.ac.in}
\affiliation{Physics and Applied Mathematics Unit, Indian Statistical Institute, 203 B.T. Road, Kolkata 700108, India}

\begin{abstract}
Compact objects which lack event horizons but still mimic black holes are gaining popularity in the literature recently. The stability of these horizonless compact objects against external perturbation, however, remains an issue. In this paper, we study quasinormal modes (QNM) of a class of naked singularity whose spacetime is matched to an exterior Schwarzschild spacetime at an outer radius $R_b$ and can cast a shadow that mimics that of a Schwarzschild black hole. We compute the QNM frequencies and find the modes to be stable. As indicated by the imaginary part of the frequencies, we find that the damping time of the modes is much larger than that of a Schwazschild black hole when the matching radius $R_b$ is close to the Schwarzschild photon sphere. The damping time continues to decrease but always remains larger than that of a Schwarzschild black hole as the matching radius gradually approaches the minimum allowed radius of $2.5M$ from the photon sphere radius of $3M$, where $M$ denotes the Schwarzschild mass. We also find that the time-domain profiles of perturbations of the mimicker have power-law tails which have same power-law dependence on time as those of the Schwarzschild black hole.
\end{abstract}


\maketitle

\section{Introduction}
The recent infrared imaging of the astrophysical compact objects Sagittarius A$^*$ (Sgr A$^*$) and M87$^*$ by the Event Horizon Telescope (EHT) collaboration have opened up a new window in observational astronomy to probe and test gravity and fundamental physics in the strong-field regime \citep{SgrA_EHT1,SgrA_EHT2,M87_EHT1,M87_EHT2,M87_EHT3}. The spacetime geometry around astrophysical compact objects is believed to be described by that of the Kerr black hole, and according to the EHT collaboration, the expected appearance of the Kerr black hole is consistent with the observed images and shadows. However, the current EHT results still leave open the possibility for accommodating  deviation from the Kerr geometry. This has led to a flurry of activities on constraining various non-Kerr geometries (both black holes and horizonless compact objects) using the observed EHT results \citep{SgrA_EHT2,test1,test2,test3,test3a,test4,test5,test6,test7, test8,test9,test10,test11,test12,test13,test14,test15,test16}. The existence of a shadow, however, is not necessarily exclusive to black holes. Several compact objects, commonly referred to as black hole mimickers, can produce black-hole-like shadow despite lacking conventional event horizons [see \citep{test1,test2,test3,test3a,test4} and references therein]. Among these, naked singularities possessing a photon sphere constitute an interesting class of black hole mimickers \citep{test3a}. An example in such a class is the  Joshi-Malafarina-Narayan (JMN-1) naked singularity \citep{JMN1}. The JMN-1 naked singularity has been shown to cast a shadow similar to that of a black hole when surrounded by a photon sphere \citep{test3a}, and the resulting shadow radius is consistent with the observed shadow radius of Sgr A$^*$ \citep{SgrA_EHT2}.

Recently, the authors in \citep{salehi1} have demonstrated that a wide class of naked singularity spacetimes belonging to P0z, P0r, and S0z types contain inner turning points for time-like geodesics which would generate an accretion-powered photosphere. As a results, the observational constraints from Sgr A$^*$ and M87$^*$ may generally exclude such types of naked singularities. The JMN-1 naked singularity with a photon sphere, however, belongs to a different type (P0j type) which lacks an inner turning point for time-like geodesics, and hence can not be excluded in general \citep{salehi1}. 

For the black hole mimickers to be astrophysically viable, they should be stable against external perturbations. Quasinormal modes (QNMs), which are harmonic oscillations with complex frequencies, play important role in this regard. QNMs of various black holes \citep{bh1,bh2,bh3,bh4,bh5,bh6,bh7,bh8,bh9,bh10} as well as other horizonless compact objects such as wormholes \citep{wh1,wh2,wh3,wh4,wh5,wh6,wh7,wh8}, naked singularities \citep{ns1,ns2,ns3,ns4,ns5}, gravastars \citep{grav1,grav2}, Schwarzschild stars \citep{star1} has been studied in the literature. In this work, we study QNMs of scalar, electromagnetic and axial gravitational perturbations and stability of the JMN-1 naked singularity whose spacetime is smoothly matched to an exterior Schwarzschild metric at a matching radius $R_b$. The authors in \citep{joshi} considered studying the QNMs of this naked singularity using the WKB method. However, they ignored the interior JMN-1 spacetime (and hence the singularity itself) and only considered the exterior Schwarzschild geometry in their calculations. As a result, the QNM frequencies they got are technically those of the exterior Schwarzschild geometry, not of the naked singularity. This is also apparent from the fact that their computed QNM frequencies are the same as those of the Schwarzschild black hole. In this work, we consider the interior JMN-1 as well as the exterior Schwarzschild geometry and compute the QNM frequencies using certain boundary conditions.

The paper is organised as follows. In Sec. \ref{sec:JMN1}, we briefly discuss the spacetime geometry of the JMN-1 naked singularity. In Sec. \ref{sec:QNM}, we consider scalar, electromagnetic and axial gravitational perturbation of the JMN-1 spacetime and compute the QNM frequencies using direct integration and Prony-fit methods. We conclude in Sec. \ref{sec:conclusion} with a brief summary of our results.

\section{The spacetime geometry of the naked singularity}
\label{sec:JMN1}

The JMN-1 naked singularity solution is described by the following metric \citep{JMN1},
\begin{eqnarray} \label{eq:JMN1}
ds^2 &=& -(1-M_0)\left(\frac{r}{R_b}\right)^{M_0/(1-M_0)}
dt^2+\frac{dr^2}{1-M_0} \nonumber \\
&& +r^2\left(d\theta^2+\sin^2\theta
d\phi^2\right)~, 
\end{eqnarray} 
where the parameter $M_0$ is limited to the range $0 \leq M_0 \leq 4/5$ (the upper limit corresponds to the requirement that the sound speed should not exceed the vacuum speed of light). The above spacetime is supported by an anisotropic fluid with the following energy density $\rho$, radial pressure $p_r$, and tangential pressure $p_\theta$:
\begin{equation} \label{eq:EM_JMN1}
\rho=\frac{M_0}{r^2},\;\;\; p_r=0,\;\;\; p_\theta= \frac{M_0}{4(1-M_0)} \rho=\frac{M_0^2}{4(1-M_0)}\frac{1}{r^2}~.
\end{equation}
The JMN-1 solution is smoothly matched to the Schwarzschild geometry
\begin{equation}
ds^2=-\left(1-\frac{2M}{r}\right)
dt^2+\frac{dr^2}{1-\frac{2M}{r}}+r^2\left(d\theta^2+\sin^2\theta
d\phi^2\right)~,
\end{equation}
at an outer radius $r=R_b$, where $R_b$ and the total mass $M$ are related to the parameter $M_0$ as $M = M_0 R_b/2$. Note that $M_0$ can be thought of as the compactness parameter. The allowed range $0 \leq M_0 \leq 4/5$ implies that $R_b\geq 2.5M$. In \citep{test3a}, it has been shown that the JMN-1 naked singularity has a photon sphere, and hence, can cast a shadow for $M_0\geq 2/3$. The naked singularity in this case acts as a black hole shadow mimicker. However, for $M_0<2/3$, the naked singularity do not cast any shadow as it does not have any photon sphere. In the present work, We consider the black hole mimicker case, i.e, $2/3\leq M_0\leq 4/5$.

For convenience, we write both the interior JMN-1 and the exterior Schwarzschild spacetimes in the general form,
\begin{equation} 
ds^2=-f(r)dt^2+\frac{dr^2}{g(r)}+h^2(r)\left(d\theta^2+\sin^2\theta d\phi^2\right)~.
\label{eq:general metric}
\end{equation}

\section{Quasinormal modes}
\label{sec:QNM}

In this section, we study QNMs of the JMN-1 naked singularity with a photon sphere. Therefore, we consider $2/3\leq M_0\leq 4/5$, i.e., $2.5 M\leq R_b\leq 3M$. We first consider a test scalar field in the background geometry given in Eq. (\ref{eq:general metric}). The wave equation for a scalar field $\Phi$ in the background geometry is given by
\begin{equation}
\square \Phi = \frac{1}{\sqrt{-g}}\partial_\mu\left(\sqrt{-g}g^{\mu\nu}\partial_\nu \Phi\right)=0~.
\label{eq:BoxPHI}
\end{equation}
Considering the ansatz $\Phi=\frac{1}{h(r)}\psi(r)e^{-i\omega t}Y(\theta,\phi)$ ($Y(\theta,\phi)$ being the spherical harmonics), we get the Schrodinger-like equation for $\psi(r)$ as
\begin{equation}
\frac{d^2\psi}{dr_{*}^2}+\left(\omega^2-V_s(r)\right)\psi=0, \;\;\quad dr_{*}=\frac{dr}{\sqrt{fg}}~,
\label{eq:SWE}
\end{equation}
where $r_{*}$ is the Tortoise coordinate, and the effective potential $V_s(r)$ is given by
\begin{equation}
V_s(r)=\frac{l(l+1)f}{h^2}+\frac{\sqrt{fg}}{h}\frac{d}{dr}\left(h'\sqrt{fg}\right)~,
\end{equation}
where a prime denote differentiation with respect to r. Note that we have interior JMN-1 spacetime for $r\leq R_b$ and exterior Schwarzschild spacetime for $r\geq R_b$. The Tortoise coordinate for these spacetimes becomes
\begin{equation}
r_{*} = \left\{
  \begin{array}{ll}
  r_{0*}\left[1-\left(\frac{R_b}{r}\right)^{\frac{3M_0-2}{2(1-M_0)}}\right]
  & \quad (r\leq R_b) \\
  (r-R_b)+2M log\left(\frac{r-2M}{R_b-2M}\right)
  & \quad (r\geq R_b) 
  \end{array}
\right.~,
\end{equation}
where $r_{0*}=2R_b/(3M_0-2)$, and the integration constants are chosen in such a way that the matching radius $r=R_b$ corresponds to $r_{*}=0$. Note that, for $M_0>2/3$, $r_{*}\to -\infty$ as $r\to 0$ and $r_{*}\to \infty$ as $r\to \infty$. Therefore, $-\infty < r_{*}\leq 0$ in the interior JMN-1 and $0\leq r_{*} < \infty$ in the exterior Schwarzschild. The effective potential for the scalar perturbation becomes
\begin{equation}
V_s = \left\{
  \begin{array}{ll}
  \frac{(1-M_0)}{R_b^2}\left[l(l+1)+\frac{M_0}{2}\right]\left(\frac{r}{R_b}\right)^{\frac{3M_0-2}{1-M_0}}
  & \quad (r\leq R_b) \\
  \left(1-\frac{2M}{r}\right)\left[\frac{l(l+1)}{r^2}+\frac{2M}{r^3}\right]
  & \quad (r\geq R_b) 
  \end{array}
\right.~.
\end{equation}
Next, we consider gravitational perturbation. For a small gravitational perturbation $h_{\mu\nu}$ to the background metric $\bar{g}_{\mu\nu}$, one write $g_{\mu\nu}=\bar{g}_{\mu\nu}+h_{\mu\nu}$, where $|h_{\mu\nu}|/|\bar{g}_{\mu\nu}|\ll 1$. Based on parity, the gravitational perturbation $h_{\mu\nu}$ is classified into axial (odd parity) and polar (even parity) perturbation. Here, we consider the axial perturbation. It is to be noted that, in vacuum background, the evolution of perturbation is governed by $\delta R_{\mu\nu}=0$, $\delta R_{\mu\nu}$ being the part of $R_{\mu\nu}$ linear in $h_{\mu\nu}$. However, this is not true in non-vacuum background in general. For a general spherically symmetric non-vacuum spacetime which is supported by an anisotropic fluid and is given by Eq. (\ref{eq:general metric}), the master equation for the axial gravitational perturbation has the same form as Eq. (\ref{eq:SWE}), but with an effective potential given by \citep{axial1} (see also \citep{bh5})
\begin{equation}
V_{ax}(r)=\frac{[ l(l+1)-2] f}{h^2}+h\sqrt{fg}\frac{d}{dr}\left(\sqrt{fg}\frac{d}{dr}\left(\frac{1}{h} \right)\right)~,
\end{equation}
which, in our case, turns out to be 
\begin{equation}
V_{ax} = \left\{
  \begin{array}{ll}
  \frac{(1-M_0)}{R_b^2}\left[l(l+1)-\frac{5M_0}{2}\right]\left(\frac{r}{R_b}\right)^{\frac{3M_0-2}{1-M_0}}
  & \quad (r\leq R_b) \\
  \left(1-\frac{2M}{r}\right)\left[\frac{l(l+1)}{r^2}-\frac{6M}{r^3}\right]
  & \quad (r\geq R_b) 
  \end{array}
\right.~.
\end{equation}
Similarly, for an test electromagnetic field, the master equation has the same form as Eq. (\ref{eq:SWE}), but with an effective potential $V_{em}=l(l+1)f/h^2$ \citep{bh6,em1} which, in our case, becomes
\begin{equation}
V_{em} = \left\{
  \begin{array}{ll}
  \frac{(1-M_0)}{R_b^2}\left[l(l+1)\right]\left(\frac{r}{R_b}\right)^{\frac{3M_0-2}{1-M_0}}
  & \quad (r\leq R_b) \\
  \left(1-\frac{2M}{r}\right)\left[\frac{l(l+1)}{r^2}\right]
  & \quad (r\geq R_b) 
  \end{array}
\right.~.
\end{equation}
The effective potentials for scalar, axial gravitational and electromagnetic perturbation can be combined into a single expression given as
\begin{equation}
V_\epsilon = \left\{
  \begin{array}{ll}
  \frac{(1-M_0)}{R_b^2}\left[l(l+1)-\frac{\epsilon}{12}(\epsilon+7)M_0\right]\left(\frac{r}{R_b}\right)^{\frac{3M_0-2}{1-M_0}}
  & \quad (r\leq R_b) \\
  \left(1-\frac{2M}{r}\right)\left[\frac{l(l+1)}{r^2}-\epsilon\frac{2M}{r^3}\right]
  & \quad (r\geq R_b) 
  \end{array}
\right.~,
\end{equation}
where $\epsilon=-1,0,3$ for scalar, electromagnetic and axial gravitational perturbation respectively.

\begin{figure}[]
\centering
\subfigure[$\; l=2$, scalar]{\includegraphics[scale=0.55]{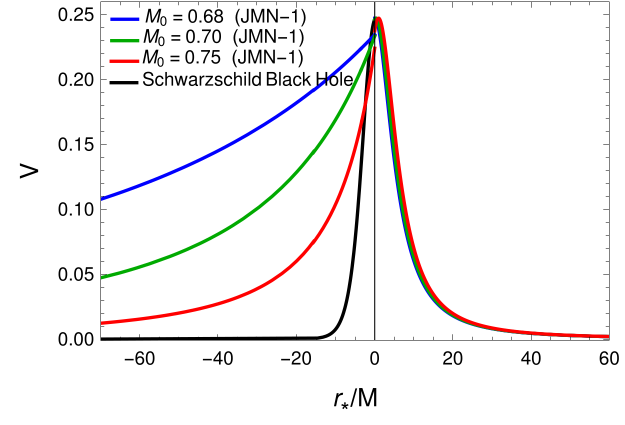}}
\subfigure[$\; l=2$, electromagnetic]{\includegraphics[scale=0.55]{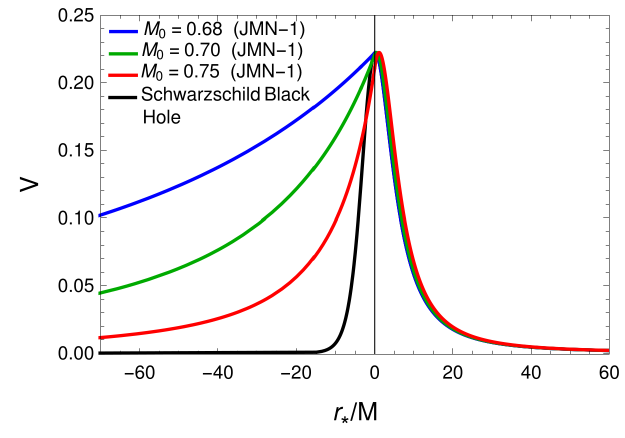}}
\subfigure[$\; l=2$, gravitational]{\includegraphics[scale=0.55]{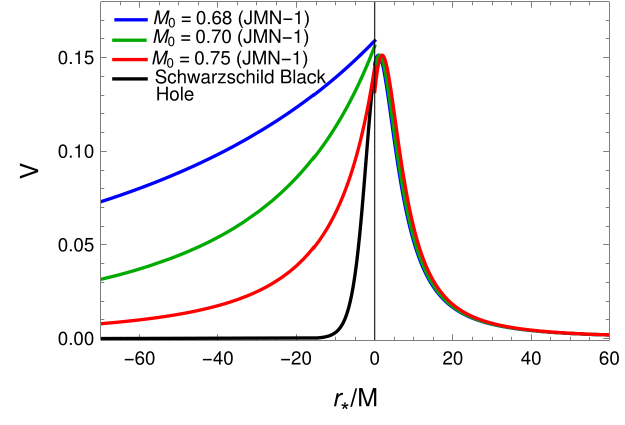}}
\caption{Plot of the effective potential for (a) scalar, (b) electromagnetic and (c) axial gravitational perturbation.}
\label{fig:effective_potential}
\end{figure}
Figure \ref{fig:effective_potential} shows the effective potential for different $M_0$ values. Note that the effective potential is discontinuous at $r=R_b$. This is because it contains $g'$ which is discontinuous at $r=R_b$. This type of discontinuity is natural in case of an interior Schwarzschild solutions \citep{star1}. Also note that the effective potential vanishes in both the limits $r_{*}\to -\infty$ ($r=0$) and $r_{*}\to \infty$ ($r\to \infty$). We denote the solution to Eq. (\ref{eq:SWE}) in the interior JMN-1 by $\psi_{in}$. Therefore, in the interior JMN-1 ($r\leq R_b$), Eq. (\ref{eq:SWE}) becomes
\begin{equation}
\frac{d^2\psi_{in}}{dr_{*}^2}+\left(\omega^2-\frac{V_0}{(r_{0*}-r_{*})^2}\right)\psi_{in}=0, \quad V_0=\frac{4(1-M_0)}{(3M_0-2)^2}\left[l(l+1)-\frac{\epsilon}{12}(\epsilon+7)M_0\right]~.
\end{equation}
The solution to the above equation is given as
\begin{equation}
\psi_{in}=\sqrt{r_{0*}-r_{*}}\lbrace c_1 J_\alpha[\omega(r_{0*}-r_{*})]+c_2 Y_\alpha[\omega(r_{0*}-r_{*})]\rbrace~,
\end{equation}
where $\alpha=\sqrt{V_0+\frac{1}{4}}$, $c_1$ and $c_2$ are integration constants, $J_\alpha$ and $Y_\alpha$ are respectively Bessel's function of first and second kind. Using the asymptotic forms of the Bessel's functions in the limit $r_{*}\to -\infty$, we obtain
\begin{equation}
\psi_{in}\sim \left((c_1-i c_2)e^{i\left[\omega(r_{0*}-r_{*})-\frac{\alpha\pi}{2}-\frac{\pi}{4}\right]}+(c_1+i c_2)e^{-i\left[\omega(r_{0*}-r_{*})-\frac{\alpha\pi}{2}-\frac{\pi}{4}\right]} \right)~.
\end{equation}
Note that, since the effective potential vanishes at the singularity, we have two independent solutions $e^{-i\omega r_{*}}$ and $e^{i\omega r_{*}}$ as $r_{*}\to -\infty$. Imposing an ingoing wave boundary conditions at the singularity, i.e., $\psi_{in}\sim e^{-i\omega r_{*}}$ as $r_{*}\to -\infty$, we get $c_2=ic_1$. Therefore, the solution in the interior JMN-1 becomes
\begin{equation}
\psi_{in}=c_1\sqrt{r_{0*}-r_{*}}\lbrace J_\alpha[\omega(r_{0*}-r_{*})]+i Y_\alpha[\omega(r_{0*}-r_{*})]\rbrace~.
\label{eq:psi_in}
\end{equation}
The term inside the curly bracket is a Hankel function of first kind.

In the exterior Schwarzschild ($r\geq R_b$), we denote the solution to Eq. (\ref{eq:SWE}) by $\psi_{ex}$. Therefore, in the exterior Schwarzschild, Eq. (\ref{eq:SWE}) becomes
\begin{equation}
\frac{d^2\psi_{ex}}{dr_{*}^2}+\left[\omega^2-\left(1-\frac{2M}{r}\right)\left(\frac{l(l+1)}{r^2}-\epsilon\frac{2M}{r^3}\right)\right]\psi_{ex}=0~.
\label{eq:SWE_ex}
\end{equation}
At spatial infinity ($r_{*}\to\infty$), the potential vanishes again, and $\psi_{ex}$ has two independent solutions $e^{i\omega r_{*}}$ and $e^{-i\omega r_{*}}$. Imposing the outgoing wave boundary condition at spatial infinity, one have $\psi_{ex}\sim e^{i\omega r_{*}}$ as $r\to \infty$. The last equation can not be integrated analytically. Therefore, to compute the QNM frequencies, we use two different numerical methods, namely the direct integration and Prony-fit method. These methods are discussed below.

\subsection{Direct integration method}
In this method, we integrate Eq. (\ref{eq:SWE_ex}) from spatial infinity (numerically, from $r=r_{int}\gg M$) towards the matching radius $r=R_b$, i.e., $r_*=0$. We start the integration with appropriate initial conditions compatible with the outgoing wave boundary condition,  with a given choice of $\omega$. We then compare the numerical solution $\psi_{ex}$ with the exact interior solution $\psi_{in}$ at the matching radius $R_b$ and check whether the interior and exterior solutions and their radial derivatives are continuous at $R_b$, i.e., we check whether $\psi_{in}=\psi_{ex}$ and $\frac{d\psi_{in}}{dr}=\frac{d\psi_{ex}}{dr}$ at $r=R_b$ ($r_{*}=0$). Generally, these continuity conditions are not satisfied for any arbitrary choice of $\omega$. We repeat the process (iterate) over different values of $\omega$ until we find a right value for which the continuity conditions are satisfied. Note that the satisfaction of the continuity conditions imply the vanishing of the Wronskian of the two solutions $\psi_{in}$ and $\psi_{ex}$ at $R_b$.

To construct appropriate initial conditions compatible with the outgoing wave boundary conditions, we expand the solution in series as
\begin{equation}
\psi_{ex}=e^{i\omega r_{*}}\sum_{n=0}^{N}a_n r^{-n}~,
\end{equation}
at the spatial infinity.
We put the above ansatz in Eq. (\ref{eq:SWE_ex}) and determine the coefficients $a_n$ order by order through a series expansion around the spatial infinity. All these coefficients $a_n$ with $n\geq 1$ can be expressed in terms of $a_0$. We set $a_0=1$ without any loss of generality. Once we get the coefficients $a_n$, we obtain the initial conditions for $\psi_{ex}$ and $\frac{d\psi_{ex}}{dr}$ for the numerical integration. It should be noted that we need to choose an appropriate numerical infinity $r_{int}$ to start the numerical integration. If we choose too large value for $r_{int}$, then  numerical instabilities may arise \citep{direct}. To avoid this, we need to choose small enough value of $r_{int}$ and large enough order of series expansion $N$ \citep{direct}. However, we should not choose too small value of $r_{int}$ that the series does not approximate the correct solution. Keeping all these in mind, we choose $r_{int}=90M$, $40M$ and $30M$ for $l=0$, $1$ and $\geq 2$ modes respectively. Also, we choose $N=20$.

\subsection{Time domain and Prony fit method}

The time-domain profile represent the temporal evolution of the perturbation. To obtain this, we re-write the wave equation (\ref{eq:SWE}) as
\begin{equation}
\frac{\partial^2}{\partial t^2}\Psi(t,r)-\frac{\partial^2}{\partial r_{*}^2}\Psi(t,r)+V_{\epsilon} \Psi(t,r)=0~,
\end{equation}
where $\Psi(t,r)=\psi(r)e^{-i\omega t}$. Using the light-cone (null) coordinates $u=t-r_{*}$ and $v=t+r_{*}$, the above equation can be written as \citep{bh7,timedomain}
\begin{equation}
4\frac{\partial^2\Psi}{\partial u\partial v}+V_{\epsilon}(u,v)\Psi=0~, 
\end{equation}
Using the appropriate discretization scheme to integrate the above equation \citep{timedomain}, one obtain
\begin{equation}
\Psi(N)=\Psi(W)+\Psi(E)-\Psi(S)-h^2\frac{V_{\epsilon}(W)*\Psi(W)+V_{\epsilon}(E)\Psi(E)}{8}+\mathcal{O}(h^4)~.
\end{equation}
where $N=(u+h,v+h)$, $W=(u+h,v)$, $E=(u,v+h)$, $S=(u,v)$ and $h$ is the integration step size in in both $u$ and $v$. The above equation can be used to compute $\Psi$ on the $u-v$ grid once we provide initial profile on some constant $u$ and constant $v$ null surfaces. We consider following Guassian initial profile on the null surfaces $u=0$ and $v=0$:
\begin{equation}
\Psi(u=0,v)=e^{-\frac{(v-v_c)^2}{2\sigma^2}}, \quad \Psi(u,v=0)=e^{-\frac{(u-u_c)^2}{2\sigma^2}}~.
\end{equation}
Once we obtain the time-domain profile, we extract the QNM frequencies by using Prony fit method. We fit the profile data with superposition of damped exponentials $\Psi(t)\simeq \sum_{j=1}^p C_j e^{-i\omega_j t}$, where $\omega_j$ and $C_j$ are the QNM frequencies and the corresponding amplitudes (see \citep{bh7}). We assume that the ringdown starts at $t=0$ \footnote{Actually, the ringdown starts at some finite time $t=t_0$. We make it zero by shifting the time axis via $t\rightarrow t-t_0$ during Prony fitting the data.} and ends at $t=Nh$ ($N\geq 2p-1$). Therefore, for each $n\in(0,N)$, the profile data $x_n=\Psi(nh)$ is
\begin{equation}
x_n=\Psi(nh)=\sum_{j=1}^p C_j z_j^n,  \quad z_j=e^{-i\omega_j h}~.
\end{equation}
Let $z_j$ be the roots of the $p$-degree polynomial
\begin{equation}
A(z)=\prod_{j=1}^{p}(z-z_j)=\sum_{k=0}^p a_k z^{p-k}, \quad a_0=1~,
\end{equation}
i.e., $A(z_j)=0$, then we have the following
\begin{equation}
\sum_{k=0}^p a_k x_{n-k}=\sum_{j=1}^p C_j z_j^{n-p} \sum_{k=0}^p a_k z_j^{p-k}=\sum_{j=1}^p C_j z_j^{n-p} A(z_j)=0~,
\end{equation}
which can be rewritten as $\sum_{k=1}^p a_k x_{n-k}=-x_n$. Putting $n=p,p+1,\cdots,N$ in this, we get $N-p+1\geq p$ linear equations which can be written in the matrix form ${\bf X}\cdot {\bf a}=-{\bf x}$, where
\begin{equation}
{\bf X}=\begin{pmatrix}
x_{p-1} & x_{p-2} & \cdots & x_0 \\
x_{p} & x_{p-1} & \cdots & x_1 \\
\vdots  & \vdots  & \ddots & \vdots  \\
x_{N-1} & x_{N-2} & \cdots & x_{N-p} 
\end{pmatrix}, \;
{\bf a}=\begin{pmatrix}
a_1\\
a_2\\
\vdots\\
\alpha_p
\end{pmatrix}, \;
{\bf x}=\begin{pmatrix}
x_p\\
x_{p+1}\\
\vdots\\
x_N
\end{pmatrix}~.
\end{equation}
The solution for ${\bf a}$ is given by ${\bf a}=-({\bf X}^{\dagger}{\bf X})^{-1}{\bf X}^{\dagger}{\bf x}$, where ${\bf X}^{\dagger}$ is the Hermitian transpose of ${\bf X}$. This yields the coefficients $a_k$ which can be used to find out the roots $z_j$ from $A(z_j)=\sum_{k=0}^p a_k z_j^{p-k}=0$. Finally, the QNM frequencies are calculated from these roots using 
\begin{equation}
\omega_j=\frac{i}{h}\ln(z_j)~.
\end{equation}

\subsection{Results}

The QNM frequencies computed using both the methods are given in Tables \ref{tab1}, \ref{tab2} and \ref{tab3}. We have also provided the QNM frequencies of the Schwarzschild black hole for comparison. Note that the QNM frequencies obtained via both the methods matches with each other. As indicated by the imaginary part $\omega_I$, the QNMs decay with time, and hence, the naked singularity with a photon sphere is stable against the perturbations considered here. Moreover, with increasing $M_0$, the real part $\omega_R$ (frequency of oscillation) decreases while the imaginary part $|\omega_I|$ (damping) increases. Therefore, the damping time $\tau=1/|\omega_I|$ decreases with increasing $M_0$ or decreasing $R_b$ ($=2M/M_0$), i.e., the damping time decreases as the matching radius $R_b$ keeps on shrinking from the photon sphere radius $3M$ ($M_0=2/3$) towards the minimum allowed radius $2.5M$ ($M_0=4/5$).

\begin{figure}[]
\centering
\subfigure[$\; l=0$, scalar]{\includegraphics[scale=0.55]{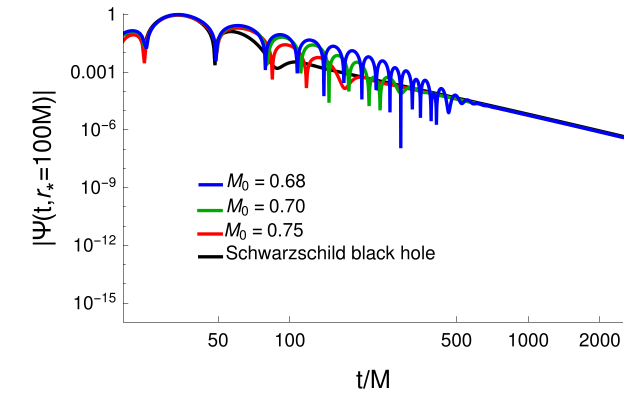}}
\subfigure[$\; l=1$, electromagnetic]{\includegraphics[scale=0.55]{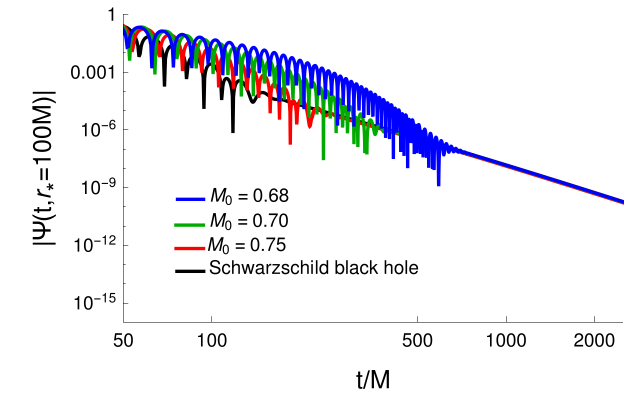}}
\subfigure[$\; l=2$, gravitational]{\includegraphics[scale=0.55]{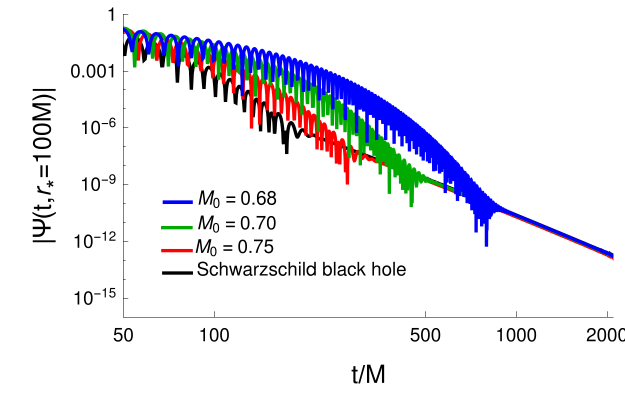}}
\caption{Time domain profile for (a) scalar, (b) electromagnetic and (c) axial gravitational perturbation.}
\label{fig:TDP}
\end{figure}

The decreasing of damping time with $M_0$ is also reflected in the time-domain profile shown in Fig. \ref{fig:TDP}. Note also that the time-domain profile of perturbation of the naked singularity has a power-law tail which has same power-law dependence on time as that of the Schwarzschild black hole.

\begin{table}[h!]
\centering
\setlength{\tabcolsep}{4pt}
\caption{QNM frequencies of the scalar perturbation. The QNM frequencies for the Schwarzschild black hole have been obtained using the Leaver method discussed in \citep{leaver}.}
 \begin{tabular}{| c | c | c | c | c | c | c |} 
 \hline
   &   &    & \multicolumn{3}{c|}{JMN-1 naked singularity} & Schwarzschild \\
  $\; l \;$ & Method & Mode & \multicolumn{3}{c|}{$M\omega=M(\omega_R+i\omega_I)$} & black hole \\
  \cline{4-6}
   &   & $n$ & $M_0=0.68$ & $M_0=0.70$ & $M_0=0.75$ & $M\omega=M(\omega_R+i\omega_I)$ \\  
  \hline
   &  & 0 & $0.10066-0.02055i$ & $0.09464-0.03381i$ & $0.08725-0.05436i$ & $0.11046-0.10490i$ \\
   &  & 1 & $0.08614-0.03752i$ & $0.06349-0.06104i$ & $0.04469-0.13523i$ & $0.08612-0.34805i$ \\
 0 & Direct & 2 & $0.07307-0.04938i$ & $0.03363-0.07521i$ & $---$ & $0.07574-0.60108i$ \\
   &  & 3 & $0.06064-0.05828i$ & $---$ & $---$ & $0.07042-0.85367i$ \\
  \cline{2-6}
   &  & 0 & $0.10067-0.02053i$ & $0.09465-0.03377i$ & $0.08724-0.05415i$ & \\
   & Prony-fit & 1 & $0.08612-0.03688i$ & $0.06493-0.06046i$ & $---$ & \\
   &  & 2 & $---$ & $---$ & $---$ & \\
  \hline
   &  & 0 & $0.28054-0.02802i$ & $0.27433-0.04571i$ & $0.27010-0.07108i$ & $0.29294-0.09766i$ \\
   &  & 1 & $0.26244-0.05404i$ & $0.23858-0.09161i$ & $0.19732-0.15484i$ & $0.26445-0.30626i$ \\
 1 & Direct & 2 & $0.24678-0.07394i$ & $0.20634-0.12439i$ & $0.12624-0.20660i$ & $0.22954-0.54013i$ \\
   &  & 3 & $0.23232-0.09045i$ & $0.17560-0.14966i$ & $---$ & $0.20326-0.78830i$ \\
     \cline{2-6}
   &  & 0 & $0.28054-0.02800i$ & $0.27432-0.04567i$ & $0.27006-0.07101i$ & \\
   & Prony-fit & 1 & $0.26244-0.05403i$ & $0.23857-0.09158i$ & $0.19729-0.15487i$ & \\
   &  & 2 & $0.24675-0.07386i$ & $0.20634-0.12448i$ & $0.12636-0.20690i$ & \\
   \hline
 \end{tabular}
\label{tab1}
\end{table}

\begin{table}[h!]
\centering
\setlength{\tabcolsep}{4pt}
\caption{QNM frequencies of the electromagnetic perturbation. The QNM frequencies for the Schwarzschild black hole have been obtained using the Leaver method discussed in \citep{leaver}.}
 \begin{tabular}{| c | c | c | c | c | c | c |} 
 \hline
   &   &    & \multicolumn{3}{c|}{JMN-1 naked singularity} & Schwarzschild \\
  $\; l \;$ & Method & Mode & \multicolumn{3}{c|}{$M\omega=M(\omega_R+i\omega_I)$} & black hole \\
  \cline{4-6}
   &   & $n$ & $M_0=0.68$ & $M_0=0.70$ & $M_0=0.75$ & $M\omega=M(\omega_R+i\omega_I)$ \\  
  \hline
   &  & 0 & $0.25762-0.02597i$ & $0.24961-0.04149i$ & $0.24093-0.06286i$ & $0.24826-0.09249i$ \\
   &  & 1 & $0.24008-0.05134i$ & $0.21523-0.08643i$ & $0.17211-0.14635i$ & $0.21452-0.29367i$ \\
 1 & Direct & 2 & $0.22484-0.07065i$ & $0.18389-0.11831i$ & $0.10742-0.19681i$ & $0.17477-0.52519i$ \\
   &  & 3 & $0.21071-0.08662i$ & $0.15384-0.14273i$ & $---$ & $0.14618-0.77191i$ \\
  \cline{2-6}
   &  & 0 & $0.25762-0.02597i$ & $0.24961-0.04149i$ & $0.24093-0.06286i$ & \\
   & Prony-fit & 1 & $0.24008-0.05134i$ & $0.21525-0.08642i$ & $0.17208-0.14640i$ & \\
   &  & 2 & $0.22481-0.07062i$ & $0.18349-0.11803i$ & $0.10793-0.19637i$ & \\
  \hline
   &  & 0 & $0.45548-0.03127i$ & $0.44819-0.04990i$ & $0.44327-0.07465i$ & $0.45760-0.09501i$ \\
   &  & 1 & $0.43513-0.06274i$ & $0.40959-0.10697i$ & $0.37335-0.18391i$ & $0.43654-0.29071i$ \\
 2 & Direct & 2 & $0.41776-0.08731i$ & $0.37561-0.14982i$ & $0.31249-0.25760i$ & $0.40119-0.50159i$ \\
   &  & 3 & $0.40188-0.10813i$ & $0.34391-0.18477i$ & $0.24368-0.30103i$ & $0.36260-0.73020i$ \\
     \cline{2-6}
   &  & 0 & $0.45549-0.03127i$ & $0.44820-0.04990i$ & $0.44328-0.07464i$ & \\
   & Prony-fit & 1 & $0.43514-0.06274i$ & $0.40960-0.10697i$ & $0.37337-0.18391i$ & \\
   &  & 2 & $0.41764-0.08734i$ & $0.37578-0.14973i$ & $0.31263-0.25771i$ & \\
   \hline
 \end{tabular}
\label{tab2}
\end{table}

\begin{table}[h!]
\centering
\setlength{\tabcolsep}{4pt}
\caption{QNM frequencies of the axial gravitational perturbation. The QNM frequencies for the Schwarzschild black hole have been obtained using the Leaver method discussed in \citep{leaver}.}
 \begin{tabular}{| c | c | c | c | c | c | c |} 
 \hline
   &   &    & \multicolumn{3}{c|}{JMN-1 naked singularity} & Schwarzschild \\
  $\; l \;$ & Method & Mode & \multicolumn{3}{c|}{$M\omega=M(\omega_R+i\omega_I)$} & black hole \\
  \cline{4-6}
   &   & $n$ & $M_0=0.68$ & $M_0=0.70$ & $M_0=0.75$ & $M\omega=M(\omega_R+i\omega_I)$ \\  
  \hline
   &  & 0 & $0.38431-0.02820i$ & $0.37585-0.04424i$ & $0.36764-0.06516i$ & $0.37367-0.08896i$ \\
   &  & 1 & $0.36510-0.05805i$ & $0.33954-0.09884i$ & $0.30389-0.17230i$ & $0.34671-0.27392i$ \\
 2 & Direct & 2 & $0.34857-0.08122i$ & $0.30709-0.13937i$ & $0.24917-0.23434i$ & $0.30105-0.47828i$ \\
   &  & 3 & $0.33338-0.10074i$ & $0.27685-0.17209i$ & $0.17241-0.26706i$ & $0.25151-0.70515i$ \\
  \cline{2-6}
   &  & 0 & $0.38433-0.02822i$ & $0.37586-0.04426i$ & $0.36769-0.06520i$ & \\
   & Prony-fit & 1 & $0.36511-0.05805i$ & $0.33955-0.09884i$ & $0.30391-0.17225i$ & \\
   &  & 2 & $0.34859-0.08146i$ & $0.30747-0.13935i$ & $0.24981-0.23534i$ & \\
  \hline
   &  & 0 & $0.60120-0.03305i$ & $0.59341-0.05192i$ & $0.58843-0.07567i$ & $0.59944-0.09270i$ \\
   &  & 1 & $0.57943-0.06808i$ & $0.55317-0.11645i$ & $0.52339-0.20183i$ & $0.58264-0.28130i$ \\
 3 & Direct & 2 & $0.56095-0.09568i$ & $0.51828-0.16584i$ & $0.46829-0.27898i$ & $0.55169-0.47909i$ \\
   &  & 3 & $0.54415-0.11927i$ & $0.48648-0.20681i$ & $0.38882-0.33391i$ & $0.51196-0.69034i$ \\
     \cline{2-6}
   &  & 0 & $0.60123-0.03307i$ & $0.59343-0.05193i$ & $0.58850-0.07570i$ & \\
   & Prony-fit & 1 & $0.57946-0.06809i$ & $0.55319-0.11646i$ & $0.52341-0.20178i$ & \\
   &  & 2 & $0.56090-0.09571i$ & $0.51836-0.16579i$ & $0.46931-0.27891i$ & \\
   \hline
 \end{tabular}
\label{tab3}
\end{table}

\section{Conclusions}
\label{sec:conclusion}
Recently, black hole mimickers are gaining popularity in the literature. However, for these horizonless compact objects to be astrophysically viable, they should be stable against external perturbations. Quasinormal mode (QNM) plays a crucial role in this regard. In this work, we have considered JMN-1 naked singularity whose spacetime is matched to an exterior Schwarzschild spacetime at an outer radius $R_b$ and can cast a black-hole-like shadow when surrounded by a photon sphere ($2.5M\leq R_b\leq 3M$). We have considered scalar, electromagnetic and axial gravitational perturbation and computed the QNM frequencies using both direct integration method and Prony-fit method. As indicated by the imaginary part of the frequencies, we find that the naked singularity is stable against the external perturbations considered in this work. We also find that the damping time of the QNM modes for all the allowed parameter values is always larger than that of the Schwarzschild black hole. The damping time continues to decrease as the matching radius gradually approaches the minimum allowed radius of $2.5M$ from the photon sphere radius of $3M$. Moreover, the time-domain profiles of perturbations of the naked singularity have power-law tails which have same power-law dependence on time as those of the Schwarzschild black hole.

It is to be noted that, for the gravitational perturbation, we have considered the axial (odd-parity) modes. The polar (even-parity) gravitational perturbation is more complex and involved as it is generally not possible to obtain a wave-like equation (Eq. (\ref{eq:SWE})) in such a case. We hope to report on this in future.

\section*{Acknowledgements}
The author is grateful to Abhisek Barman Maji for useful discussions. The work is supported by a Start-Up research grant provided by ISI Kolkata, India.

\end{document}